\documentclass[10pt,journal]{IEEEtran}

\usepackage[T1]{fontenc}
\usepackage{cite}
\usepackage{graphicx}
\usepackage{tikz}
\usetikzlibrary{positioning,arrows.meta}
\usepackage{booktabs}
\usepackage{array}
\usepackage{url}
\usepackage[hidelinks]{hyperref}
\usepackage{orcidlink}

\newcolumntype{L}[1]{>{\raggedright\arraybackslash}p{#1}}
\newcolumntype{C}[1]{>{\centering\arraybackslash}p{#1}}
\newsavebox{\evidencematuritybox}
\title{From Semantic Intent to Validated Core Actions: GenAI and Agentic AI for 6G Core Management}

\author{Anjie~Qiu$^{*}$~\orcidlink{0009-0000-4419-6023}, Manjunath~Reddy~Chavva~Balannagari$^{*}$~\orcidlink{0009-0002-4557-4641}, Donglin~Wang$^{*}$~\orcidlink{0009-0003-2776-4238} and Hans~D.~Schotten$^{*+}$~\orcidlink{0000-0001-5005-3635}\\
{\small\textit{$^{*}$Institute for Wireless Communication and Navigation, RPTU University Kaiserslautern-Landau}}\\
{\small\textit{$^{+}$Intelligent Networks Research Group (IN), German Research Center for Artificial Intelligence (DFKI)}}\\
{\small Kaiserslautern, Germany; \{aqiu, manjunath, donglin.wang, schotten\}@rptu.de; schotten@dfki.de}}

\begin{document}

\maketitle

\begin{abstract}
Semantic 6G Core management requires translating user, service, application, and session intent into validated mobility and session actions rather than free-form model outputs. We systematize a frozen 148-source evidence base spanning GenAI, Agentic AI, intent-based networking, 5G Core (5GC) analytics and management, RAN automation, trustworthy agents, digital twins, applications, and telecom benchmarks. The coding identifies 33 Direct sources (22.3\%); 66 sources (44.6\%) remain at concept/architecture maturity (L0--L1), while 22 of 54 L3--L5 sources are Direct. Peer-reviewed implementations now reach intent parsing, configuration, service/slice orchestration, Network Data Analytics Function (NWDAF) analytics, fault remediation, and UPF steering, yet no source realizes an end-to-end typed semantic mobility/session loop. Based on this boundary, the survey contributes a released per-source matrix, a control-loop lens, an application-demand map, the typed interface $\mathcal{G}_{\mathrm{sem}}=\langle I,S,A,V,O\rangle$, and task-card and metric blueprints for failure-localizing evaluation.
\end{abstract}

\begin{IEEEkeywords}
6G Core, Agentic AI, Generative AI, semantic management, intent-based networking, network automation, RAN-Core coordination, zero-touch networking.
\end{IEEEkeywords}

\section{Introduction}

6G services are user-centric, AI-native, and context-aware, with requirements varying across mobility, session continuity, quality of experience (QoE), reliability, latency, energy, edge affinity, and policy. In such settings, conventional network management is insufficient if it only reacts to telemetry or optimizes predefined QoS parameters. The missing layer is semantic: a 6G Core should be able to interpret user, application, service, and session intent, construct a context-rich state, and translate that state into validated mobility and session-management actions.

GenAI and Agentic AI offer complementary foundations for this shift. GenAI is a model capability for telecom knowledge representation, intent parsing, telemetry summarization, multimodal context synthesis, and candidate generation, uses documented across diagnosis, configuration, optimization, and operations support \cite{celik2024dawn_generative_ai_6g,zhou2025llm_telecommunications_survey,liu2025llm_network_operations_management,ogenyi2025ai_native_6g_review}. Agentic AI is a system capability that places such models inside observation, planning, tool use, memory, grounding, validation, execution, monitoring, rollback, and reflection \cite{jiang2026future_intelligent_communications}. Multimodal and semantic-communication work broadens the input from text to image, video, audio, and cross-modal tokens \cite{taha2026genai_multimodal_content,jiang2025large_ai_multimodal_semcom,qiao2025token_communications}. Neither multimodal generation nor a generic agent loop, however, establishes validated semantic mobility and session management in the 6G Core.

This paper is therefore organized as a focused systematization around three synthesis questions. \emph{RQ1:} Which semantic inputs and network/service-management action surfaces are covered by current work? \emph{RQ2:} Where does direct evidence for 6G Core mobility/session management stop, and which standards, RAN systems, or evaluation substrates only constrain or support it? \emph{RQ3:} Which grounding, validation, assurance, and evaluation mechanisms are missing before semantic intent can safely affect a live service lifecycle? These questions are answerable from the coded literature and separate observed evidence from the interface and benchmark blueprints proposed by this survey.

The novelty is not another generic AI-for-6G catalog. We treat GenAI and Agentic AI as network/service-management mechanisms, make typed mobility/session action surfaces and validation contracts first-class survey axes, and connect application-driven semantic demands to provisioning, assurance, service-level agreement, objective, and key performance indicator (SLA/SLO/KPI) translation, operator accountability, benchmark task cards, and measurable failure modes.

\subsection{Contributions}

This systematization survey makes five contributions:
\begin{itemize}
  \item It defines semantic management for 6G Core networks as the translation of user, application, service, and session intent into validated mobility/session-control actions.
  \item It defines a compact control-loop comparison lens that separates multimodal GenAI capability from Agentic AI control-loop role and prevents adjacent work from being overstated as direct core-management evidence.
  \item It publishes a complete current-snapshot coding matrix and derives quantitative findings by publication status, directness, maturity, deployment layer, action surface, and full-text status; it also maps representative 6G/GenAI applications to semantic demands and core action surfaces.
  \item It derives \(\mathcal{G}_{\mathrm{sem}}=\langle I,S,A,V,O\rangle\) as an evidence-based comparison interface for intent, semantic state, candidate actions, validation contracts, and outcome traces, and positions its semantic-core specialization against the monitor-analyse-plan-execute over shared knowledge (MAPE-K) loop, RFC~9315, ETSI Zero-touch network and Service Management (ZSM), and 3GPP intent-driven management.
  \item It proposes representative benchmark task cards and an evaluation taxonomy that localize failures across parsing, state construction, action generation, validation, execution, monitoring, and reflection.
\end{itemize}

\subsection{Comparison with Existing Surveys}

Prior GenAI-for-6G, LLM-for-networking, autonomous-management, semantic-communication, IBN, and digital-twin surveys are strong on model families, telecom tasks, intent lifecycles, or modality-specific communication, but none treats \emph{typed core mobility/session actions} as a first-class axis paired with validation contracts and task-card evaluation. Table~\ref{tab:prior-survey-comparison} makes this positioning visible before the technical synthesis.

\begin{table*}[t]
  \centering
  \caption{Compact positioning against prior survey streams. Y denotes that the axis is treated as a first-class survey axis; P denotes partial or adjacent coverage; -- denotes that the axis is not a primary focus.}
  \label{tab:prior-survey-comparison}
  \scriptsize
  \begin{tabular}{L{0.21\textwidth}L{0.25\textwidth}C{0.10\textwidth}C{0.10\textwidth}C{0.10\textwidth}L{0.17\textwidth}}
    \toprule
    Survey Stream & Primary Contribution & Agentic Loop & Typed Core Actions & Validation / Evaluation & Residual Boundary \\
    \midrule
    GenAI/LLM for telecom \cite{celik2024dawn_generative_ai_6g,zhou2025llm_telecommunications_survey,liu2025llm_network_operations_management,ameur2026llm_agentic_5g6g_survey} & Model families, telecom knowledge, agent architectures, diagnosis, configuration, and operations support. & P & -- & P & Capability taxonomies do not expose bounded mobility/session actions. \\
    Intent-based and autonomous management \cite{leivadeas2023survey_intent_based_networking,mehmood2023intent_driven_anm,ullah2025autonomous_network_management_6g} & Intent lifecycle, orchestration, assurance, and autonomous-management domains. & P & P & P & Mostly operator/service/slice intent rather than user-session contracts. \\
    Semantic communication \cite{getu2024semantic_communication_survey,liang2025genai_semantic_communication_networks} & Meaning representation, semantic transmission, and multimodal reconstruction. & -- & -- & P & Transmission semantics are not core-management semantics. \\
    Agentic AI and multi-agent surveys \cite{jiang2026future_intelligent_communications,wang2024llm_autonomous_agents_survey,guo2024llm_multi_agents_survey} & Planners, tools, memory, world models, grounding, reflection, and coordination. & Y & -- & P & Generic agent loops lack standards-bounded 5GC action interfaces. \\
    Network digital twins \cite{raza2025network_digital_twin_survey,naeem2025genai_driven_digital_twins} & Twin architectures, synchronization, what-if analysis, and evaluation substrates. & P & -- & P & Evaluation substrate is rarely coupled to semantic core task episodes. \\
    \textbf{This survey} & Evidence coding, application demands, management lifecycle, $\mathcal{G}_{\mathrm{sem}}$, and benchmark task cards. & \textbf{Y} & \textbf{Y} & \textbf{Y} & Focused design/evaluation agenda, not deployment evidence. \\
    \bottomrule
  \end{tabular}
\end{table*}

\section{Review Methodology and Scope}
\label{sec:methodology}

The evidence base is treated as a coded dataset rather than a citation list. The frozen snapshot contains 148 sources published or available through August 15, 2026. Discovery used arXiv, Crossref and publisher metadata, official 3GPP/ETSI/IETF/ITU repositories, and authenticated database queries. The final audit recorded Q1--Q7 result counts from IEEE Xplore and Scopus and completely dispositioned bounded IEEE Q2/Q3/Q6 exports; those exports added 52 peer-reviewed, full-text-screened sources after deduplication and two screening passes. Scopus metadata export required a separate personal account, and Web of Science remained unavailable after institutional sign-on in the frozen audit. We disclose these limits rather than reconstruct unavailable records or claim database-exhaustive coverage.

The query families combine GenAI/LLM/LAM/Agentic AI with 5G/6G Core, network/service management, IBN, ZSM, NWDAF, semantic communication, RAG/KG, safety, digital twins, testbeds, and telecom-agent benchmarks. The Supplementary Material records canonical strings, search dates, result counts, export boundaries, deduplication rules, exclusions, publisher backfill, and access limitations.

Inclusion requires at least one explicit role in semantic input, intent translation, a core or adjacent action surface, standards/procedure constraints, grounding or validation, application demand, or evaluation methodology. Records are deduplicated by DOI, then arXiv identifier, then normalized title and author/year; peer-reviewed versions replace preprints when they represent the same work. Each retained source has one row coding publication status, stream, control target, intent source, semantic input, action surface, grounding, validation, deployment layer, L0--L5 maturity, directness, full-text status, claim role, evidence location, and gap.

Inclusion is deliberately restrictive rather than exhaustive: sources without a network-management role were excluded rather than retained for coverage, so the reference count reflects coded evidence rather than breadth of citation. The complete coding matrix, the coder and adjudication files, and the claim-level audit are released as Supplementary Material (\texttt{evidence\_coding\_matrix.csv} and \texttt{.md}), so every distribution reported below can be recomputed from the released data.

The directness code is evidentiary rather than evaluative: \emph{Direct} sources address semantic core management or intent-to-action validation; \emph{Constraint} sources define standards, procedures, analytics, policy, or lifecycle vocabulary; \emph{Adjacent} sources contribute RAN, application, SemCom, or generic agent evidence; \emph{Substrate} sources provide benchmarks, simulators, digital twins, or testbeds; and \emph{Background} sources define concepts and taxonomies. Maturity runs from L0 concepts/surveys, through L1 architectures/standards, L2 offline benchmarks or analytics, L3 simulation, L4 implementation/emulation/testbed evidence, to L5 live or integrated prototypes.

The snapshot comprises 116 peer-reviewed articles, 19 preprints, 11 standards/recommendations/RFCs, one Internet-Draft, and one doctoral thesis. Claim-level full-text screening covers 146 sources (98.6\%); two scope-only records remain abstract-screened.

A 22-source sample frozen against the earlier 85-source snapshot underwent two isolated AI-assisted coding passes over hash-locked versions, followed by adjudication. Action Surface ($\kappa=0.789$), Evidence Maturity ($\kappa=0.877$), and Directness ($\kappa=0.825$) met the prespecified diagnostic threshold; lower-agreement application axes were recoded and adjudicated. The 63 later additions received full-text claim-boundary checks but were not added retrospectively; the released per-source coding, evidence locations, coder outputs, and adjudication trail let this process be checked independently.

\begin{figure*}[t]
  \centering
  \includegraphics[width=\textwidth]{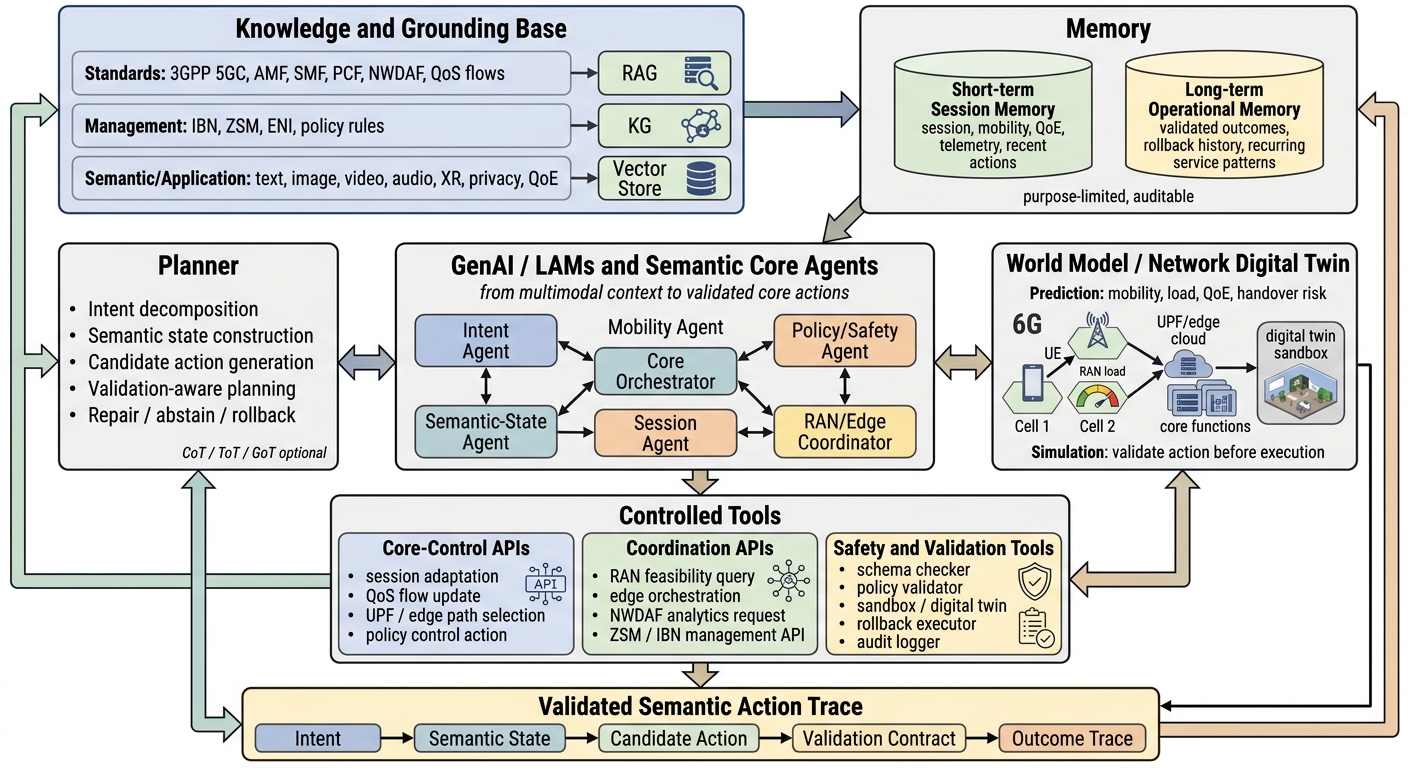}
  \caption{Evidence-synthesized architecture for semantic 6G Core management. Knowledge, memory, planning, and world-model components inform the agent layer, but every proposal reaches the network only through controlled tools and a validated action trace. Semantic cognition therefore remains separated from authorized execution by grounding, feasibility, and rollback-aware validation.}
  \label{fig:agentic-semantic-core-architecture}
\end{figure*}

\section{Foundations: Semantic Management, GenAI, Agentic AI, IBN, and Standards}

The survey distinguishes three neighboring concepts. Semantic communication focuses on preserving or transmitting meaning and has developed as a communication-theoretic and AI-enabled research stream \cite{getu2024semantic_communication_survey}. Intent-Based Networking (IBN) focuses on translating high-level objectives into network behavior and provides the closest management-side precursor for intent lifecycle, abstraction, and assurance \cite{clemm2022rfc9315_ibn,leivadeas2023survey_intent_based_networking,mehmood2023intent_driven_anm}. Semantic core management focuses on using meaning as a control input for mobility, session continuity, policy control, user-plane adaptation, and RAN-Core coordination.

IBN is the closest precursor because it already defines intent ingestion, translation, orchestration, assurance, monitoring, compliance assessment, and lifecycle concepts \cite{clemm2022rfc9315_ibn}. Classical surveys establish the lifecycle foundation \cite{mehmood2023intent_driven_anm,leivadeas2023survey_intent_based_networking}, while recent systems add KG/RAG grounding, intent co-creation, multi-operations-support-system (OSS) planning, and catalog-backed execution \cite{njah2026zerotouch_agentic_genai,ghebache2026intentweave,ksentini2026dmo_gpt,tranoris2026intent_cocreation_naas,haichour2025oss_gpt}. BSS-side work extends the lifecycle from business intent to product and service orders \cite{gevez2026intent_bss}. 3GPP intent-driven management services place intent within mobile-network specifications \cite{threegpp2024ts28312,threegpp2025tr28914}. Mekrache provides a long-form GenAI-for-IBN view \cite{mekrache2026genai_ibn_6g}, and Jiang et al. evaluate a multi-agent intent-to-action pipeline for 6G slice provisioning \cite{jiang2026agenticaiempoweredintentbased}. The semantic-core-management step is to specialize these ideas to user/session state and executable core mobility/session actions.

Standards grounding is separate from agentic evidence. 3GPP TS 23.501 and TS 23.502 define the 5G System (5GS) architecture and procedures that a semantic action schema must respect \cite{threegpp2026ts23501,threegpp2026ts23502}. TS 23.288 anchors NWDAF analytics exposure; related studies add analytics, model/slice lifecycle, and signaling evidence \cite{threegpp2026ts23288,gkonis2024nwdaf_ml_6g,daniel2026enhanced_open_source_nwdaf,roy2025aiaas_nwdaf,abbas2021nwdaf_slice_lifecycle,manias2022nwdaf_signaling_traffic}. Core-agent and policy studies contribute capability, authorization, URSP, and service-interface constraints \cite{li2026ai_agent_6g_core_3gpp,kasabov2026hypr,tornyai2022intent_upf_kubernetes}.

ETSI ZSM and Experiential Networked Intelligence (ENI) specifications define zero-touch, slicing, closed-loop, and experiential-management constraints \cite{etsi2019zsm002,etsi2021zsm003,etsi2021zsm00901,etsi2026eni005}. The cited Release~20 5GS specifications were still unapproved drafts at the evidence cutoff. Collectively, these sources constrain vocabulary and admissible procedures; they do not demonstrate GenAI- or Agentic-AI-based semantic mobility/session control.

The surveyed design space is organized along five recurring axes: intent source, semantic state, action surface, grounding/validation, and deployment/evaluation. These axes populate the evidence synthesis in Section~\ref{sec:evidence-systematization} under the coding rules of Section~\ref{sec:methodology}; the full per-source coding matrix and detailed per-system comparison are provided as Supplementary Material.

\subsection{From GenAI to Agentic AI in Network Management}

This survey treats GenAI as an enabling model family and Agentic AI as a control-loop paradigm. GenAI can parse intent, generate structured outputs, summarize telemetry, explain anomalies, synthesize application context, or produce candidate configurations; domain tuning can improve packet, routing, and performance analysis without itself creating a control loop \cite{kan2024mobile_llama}. Agentic AI is needed when generated candidates must become bounded actions in a changing environment. This distinction matters because semantic core management cannot be reduced to asking an LLM for a handover decision. A semantic 6G Core needs a controlled agentic loop that observes state, generates typed candidate actions, validates them, coordinates with RAN/edge agents, executes only through authorized tools, and monitors outcomes.

\subsection{Multimodal GenAI Scope For 6G Core Applications}

GenAI should be treated as broader than text generation. Generated or interpreted text, image, video, audio, sensing traces, and cross-modal tokens can all supply evidence for semantic state. Multimodal GenAI, token-communication, and generative semantic-communication work shows how these signals can be aligned, compressed, reconstructed, or represented as semantic tokens \cite{taha2026genai_multimodal_content,jiang2025large_ai_multimodal_semcom,qiao2025token_communications,liang2025genai_semantic_communication_networks,ren2026generative_semantic_communication,ren2025genai_meets_semantic_communications}. This subsection classifies those evidence channels; Section~\ref{sec:application-demands} instead maps application meaning to mobility/session demands. The distinction is operational: modality changes what enters semantic state, whereas the authorized action surface remains session, mobility, user-plane, edge, policy, and assurance control \cite{celik2024dawn_generative_ai_6g,getu2024semantic_communication_survey,jiang2026future_intelligent_communications,naeem2025genai_driven_digital_twins,yang2025large_generative_dt_6g}.

\noindent\textbf{Generated text} is the most immediate interface. It can express user intent, operator intent, application goals, service descriptions, trouble reports, policy drafts, explanations, and post-hoc audit summaries. Telecom LLM and network-operations surveys already position language models as tools for telecom knowledge processing, configuration, diagnosis, optimization, and operator support \cite{zhou2025llm_telecommunications_survey,liu2025llm_networking_workflow,liu2025llm_network_operations_management,zou2026llms_6g_standard_on_device}. For the 6G Core, the important object is not the text itself, but the structured intent and validation contract extracted from it: target session, service class, latency or reliability bound, mobility context, privacy constraint, allowed degradation, and escalation rule. Text generation is therefore useful for intent interfaces, policy explanation, and operator copilots, but unsafe if it directly emits executable core actions without grounding and validation.

\noindent\textbf{Generated image and visual context} matter when applications are spatial, immersive, or environment-aware. Examples include AR guidance, industrial inspection, vehicular perception support, teleoperation dashboards, radio-coverage maps, digital-twin visual states, and visual summaries of network or service degradation. Image-oriented generative semantic communication and token-communication work suggests that visual tasks can be represented through prompts, tokens, semantic descriptions, and contextual side information rather than raw pixels alone \cite{qiao2025token_communications,qiao2024latency_aware_generative_semcom}. For semantic core management, image generation or image understanding can provide scene-level context: whether a user is in a dense crowd, whether an AR task is safety-critical, whether visual quality can be degraded, or whether an edge-rendering path is needed. The core action remains typed and network-facing, such as session adaptation, edge/UPF selection, QoS-flow adjustment, or RAN feasibility negotiation.

\noindent\textbf{Generated video and temporal scenes} are especially relevant to XR, telepresence, digital twins, autonomous mobility, and remote control. Generative video semantic communication reconstructs video from descriptions, first frames, sketches, and diffusion-based large models, making it a useful example of temporal semantic workload under bandwidth and channel constraints \cite{yin2025generative_video_semcom}. Video generation or prediction can support what-if scenario construction: future user movement, expected visual-scene complexity, bandwidth bursts, edge rendering demand, or handover-sensitive service phases. In this role, GenAI becomes a scenario and workload generator for evaluation and planning. The 6G Core can use the resulting semantic state to anticipate session continuity risk, select a user-plane path, coordinate with RAN/edge resources, or request validation in a network digital twin before execution \cite{ahmadi2021networked_twins_6g,raza2025network_digital_twin_survey,naeem2025genai_driven_digital_twins,yang2025large_generative_dt_6g,zaki2026reference_ndt_6g}.

\noindent\textbf{Generated audio and speech} support conversational intent, accessibility, emergency interaction, multilingual service requests, and audio-scene awareness. Audio semantic-communication work shows that lower-dimensional audio semantics can be transmitted and regenerated through conditional diffusion models under noisy channels, reinforcing the distinction between raw bit recovery and meaning-preserving service quality \cite{grassucci2023diffusion_audio_semcom}. Speech can express user goals more naturally than structured service descriptors, while audio context may signal whether the session is conversational, safety-critical, latency-sensitive, or tolerant to quality degradation. For the 6G Core, the value is again semantic abstraction: convert speech or audio context into intent, QoE class, continuity requirement, and privacy constraint, then validate any resulting session-control action.

The scope is multimodal but not content-centric. Wireless LMM work adds physical-symbol grounding, RAG, causal or neuro-symbolic reasoning, and feedback alignment \cite{xu2024lmm_ai_native_wireless}. Modality changes the evidence entering semantic state, not the authorized control primitives. The management problem is to reduce those artifacts to typed schema objects, validate them against current state, standards, and policy, and produce bounded mobility/session proposals rather than free-form recommendations.

The LAM-to-Agentic-AI tutorial supplies the component vocabulary \cite{jiang2026future_intelligent_communications}. Li et al.'s Agentic-AI Core supplies the strongest direct architecture seed for core-network placement, with NetGPT, network chain composition, toolbox use, public memory, and sandbox verification \cite{li2025agentic_ai_core}. Standards-facing autogenic and Network Control Intelligence perspectives add staged autonomy, control delegation, governance, and interface boundaries \cite{djukic2026autogenic_network_management,zhang2026trustworthy_autonomous_networking}. This survey specializes these components into a 6G Core semantic-management architecture.

\noindent GenAI and Agentic AI play complementary but distinct roles: GenAI supplies interpretation and generation over multimodal context, while Agentic AI supplies the observe--plan--validate--execute--reflect loop that turns candidates into bounded actions. For the 6G Core, the authorized action surface is modality-invariant; multimodal richness enters through the semantic state, not through new control primitives. Keeping these two capabilities separate is the survey's main guard against reading generative capability as core-management capability.

\section{Application-Driven Semantic Demands for 6G Core Management}
\label{sec:application-demands}

6G and GenAI applications should be read as sources of semantic intent, multimodal state, QoE constraints, and validation requirements. For readability before the formal schema is introduced, we use \(\mathcal{G}_{\mathrm{sem}}=\langle I,S,A,V,O\rangle\) as a shorthand for five objects: intent, semantic state, candidate action, validation contract, and outcome trace. The 6G Core does not manage generated scenes, video, audio, haptics, road perception, industrial twins, sensing maps, or personal-agent conversations as content objects. Its semantic-management role is narrower and more operational: reduce application meaning into typed mobility/session requirements, construct a fresh and auditable state, propose bounded core-network actions, validate those actions against policy and feasibility constraints, and monitor whether the semantic goal was preserved. International Mobile Telecommunications 2030 (IMT-2030) usage scenarios, immersive-communication studies, metaverse and multi-access edge computing (MEC) analyses, V2X and NTN surveys, industrial and tactile-Internet studies, smart-city work, and wireless LMM work motivate this application-driven view \cite{itur2023imt2030_framework,shen2023immersive_communications_6g,yu2023sixg_mobile_edge_metaverse,mizmizi2021sixg_v2x_orchestrated_sensing,mahboob2024ai_empowered_ntn_6g,padhi2021sixg_industrial_ioe,chaudhari2025tactile_internet_6g,murroni2023sixg_smart_city,xu2024lmm_ai_native_wireless}.

\noindent An application artifact becomes relevant to the 6G Core only when it changes what must be preserved, adapted, or refused at the session boundary. A generated XR scene may imply motion-to-photon sensitivity and edge-rendering locality; a road-scene summary may imply safety-critical continuity and priority handling; a remote-surgery haptic stream may imply privacy, auditability, and safe refusal; an NTN mission context may imply delay tolerance and path robustness. These meanings are not equivalent to packet headers or QoS classes. They are semantic constraints that must be translated into network-facing objects before they can influence mobility, session, policy, or user-plane behavior.

\noindent Across application classes, five recurring demand axes appear. The first is \emph{continuity under mobility}: the application cares whether the service meaning survives handover, congestion, or changing access rather than merely whether a bearer remains active. The second is \emph{latency/reliability criticality}: the action boundary differs between immersive entertainment, cooperative driving, industrial control, and healthcare even when all request low latency. The third is \emph{edge and user-plane locality}: generated or interpreted context may require rendering, inference, control, or privacy-sensitive processing close to the user, making UPF/edge affinity part of the semantic state. The fourth is \emph{policy and safety scope}: privacy, consent, emergency priority, fairness, preemption, and mission criticality determine whether an action is admissible. The fifth is \emph{graceful degradation}: many applications can tolerate bounded quality reduction, but only if the allowed degradation target, duration, and user impact are explicit.

\noindent GenAI makes these demands richer but also less deterministic. Text, speech, images, video, sensing, and cross-modal tokens can express user goals, infer scene context, predict workload bursts, summarize incidents, generate what-if scenarios, and expose user preferences. This is useful for semantic management because the network can reason over intent and context before a failure occurs. It is also risky because generated artifacts may be incomplete, stale, hallucinated, privacy-sensitive, or inconsistent with policy. Therefore, GenAI outputs should enter the 6G Core as evidence-bearing semantic inputs with uncertainty, provenance, and confidence, not as direct commands.

\noindent The 6G Core action surface is the point where application meaning becomes operational. Application demands can affect Session Management Function (SMF)-facing Protocol Data Unit (PDU) session and QoS-flow adaptation, Policy Control Function (PCF)-facing policy constraints, NWDAF-facing analytics and freshness checks, User Plane Function (UPF)-facing path or edge-affinity changes, Access and Mobility Management Function (AMF)-facing mobility context, RAN-facing feasibility requests, and safety actions such as abstain, repair, rollback, or escalate. This interpretation keeps the survey focused: application studies motivate why semantic management is needed, while standards, NWDAF, Agentic AI, RAN feedback, safety validation, and digital twins constrain how such management can be made trustworthy.

Table~\ref{tab:application-semantic-demands} operationalizes the five axes as an application-class matrix. The markers H, M, and L denote high, medium, and low salience for semantic core management, not application importance. An axis is coded H when it directly constrains action admissibility, timing, continuity, or safety in most representative episodes; M when it changes action selection only under particular contexts; and L when it is normally secondary or activated only in exceptional cases. For graceful degradation, high salience includes both a central fallback requirement and an explicit non-degradation safety boundary, because either must be encoded in the validation contract. These are survey-synthesized ordinal codes, not measured application scores; the companion application-demand coding file records each row's rationale and full-text boundary.

\begin{table*}[t]
  \centering
  \caption{Application-demand map for 6G/GenAI services. H/M/L mark salience for semantic core management, not application importance.}
  \label{tab:application-semantic-demands}
  \tiny
  \setlength{\tabcolsep}{2pt}
  \begin{tabular}{L{0.115\textwidth}L{0.125\textwidth}C{0.045\textwidth}C{0.055\textwidth}C{0.050\textwidth}C{0.050\textwidth}C{0.050\textwidth}L{0.155\textwidth}L{0.205\textwidth}}
    \toprule
    Application Class & Artifact / State Source & Mobility Continuity & Latency / Reliability & Edge / UP Locality & Policy / Safety & Graceful Degradation & Core-Network Action Surface & Application-Specific Open Gap \\
    \midrule
    XR / AR / metaverse \cite{shen2023immersive_communications_6g,yu2023sixg_mobile_edge_metaverse} & Generated scene, gaze/pose, QoE feedback. & M & H & H & M & M & QoS/session adaptation, edge/UPF affinity, RAN feasibility. & Bind scene-level QoE, pose dynamics, and degradation tolerance to session actions. \\
    Holographic / volumetric media \cite{shen2023immersive_communications_6g,yu2023sixg_mobile_edge_metaverse,yin2025generative_video_semcom} & 3D scenes, point clouds, semantic tokens. & M & H & H & L & M & User-plane path, edge placement, QoS-flow adaptation. & Represent bursty volumetric load and rendering locality as validated path/QoS decisions. \\
    V2X / autonomous mobility \cite{mizmizi2021sixg_v2x_orchestrated_sensing} & Multimodal sensing, intent prediction, road summaries. & H & H & H & H & H & Session continuity, priority handling, path adaptation. & Preserve safety-priority mobility semantics without bypassing policy or fairness controls. \\
    Integrated sensing and communication (ISAC) services \cite{itur2023imt2030_framework,mizmizi2021sixg_v2x_orchestrated_sensing,xu2024lmm_ai_native_wireless} & Sensing traces, radio maps, object/location context. & M & H & H & M & M & Mobility-context update, RAN feasibility, edge/path adaptation. & Bind sensing freshness, provenance, and uncertainty to core-state updates before action. \\
    Industrial automation / robotics \cite{padhi2021sixg_industrial_ioe,chaudhari2025tactile_internet_6g,naeem2025genai_driven_digital_twins} & Task plans, digital-twin state, machine vision. & M & H & H & H & H & Local breakout, QoS control, rollback/escalation. & Preserve deterministic control and local-privacy constraints while using GenAI for context. \\
    Remote healthcare / surgery \cite{chaudhari2025tactile_internet_6g} & Video/audio/haptic semantic streams. & L & H & H & H & H & ultra-reliable low-latency communication (URLLC)-like session treatment, policy validation, safe refusal. & Encode medical criticality, consent, auditability, and escalation before any action. \\
    Smart city / emergency response \cite{murroni2023sixg_smart_city,itur2023imt2030_framework} & Incident summaries, crowd/traffic signals, reports. & M & H & H & H & M & Slice/session priority, policy-aware resource control. & Make emergency priority auditable without unsafe blanket preemption or unfair starvation. \\
    Non-terrestrial network (NTN) / UAV / maritime \cite{mahboob2024ai_empowered_ntn_6g,itur2023imt2030_framework} & Mission intent, air/space/sea state, intermittent-link context. & H & M & M & M & H & Access/path adaptation, session persistence. & Bind intermittent coverage, delay tolerance, and high-Doppler state to robust session decisions. \\
    AI-native personal/service agents \cite{wang2024llm_autonomous_agents_survey,xu2024llm_agents_6g_networks,zou2026llms_6g_standard_on_device} & Service intents, preference models, conversational requests. & M & M & H & H & M & User/session policy, service continuity, bounded adaptation. & Prevent personalized agent requests from becoming uncontrolled or privacy-violating core actions. \\
    \bottomrule
  \end{tabular}
\end{table*}

\noindent Across these cases, an application artifact becomes an \emph{IntentObject} only when its target session, goal, priority, uncertainty, privacy scope, and degradation tolerance are explicit. Network telemetry, mobility, load, edge affinity, freshness, provenance, and confidence form the \emph{SemanticState}. A \emph{CandidateAction} then reaches a bounded core surface; the \emph{ValidationContract} checks policy, feasibility, blast radius, and rollback; and the \emph{OutcomeTrace} records continuity, QoE, latency, reliability, energy, user impact, and audit evidence.

\noindent These application classes motivate typed benchmark episodes but do not yet expose standardized semantic-control interfaces. Evaluation must therefore test whether a system preserves application meaning from intent and state construction through bounded action, validation, admissible tool use, and auditable outcome, rather than stopping at knowledge QA or intent parsing. Application studies define service demands, semantic communication and GenAI represent context, standards constrain the management vocabulary, and Agentic AI supplies the loop; the missing interface is their disciplined composition through \(\mathcal{G}_{\mathrm{sem}}\), not unconstrained control from generated content.

\section{Evidence Systematization and Quantitative Findings}
\label{sec:evidence-systematization}

The comparison unit is a management control loop rather than a model family. For each source, we ask who supplies intent, which semantic state is constructed, what action surface is reached, how the proposal is grounded and validated, where it is deployed, and what level of evidence supports the claim. This lens distinguishes an LLM that summarizes telemetry from an agent that can propose a service change, and both from a bounded system that can validate, execute, monitor, and reverse a core-network action.

\noindent\textbf{Finding 1: direct evidence has grown but remains action-fragmented.}
Within the retained corpus, 33 of 148 sources (22.3\%) are coded Direct. Architecture and signaling work now places agents, intent interfaces, planners, and executors in the core \cite{li2025agentic_ai_core,solar2026llm_signaling,yu2026collaborative_network_agents,merces2026agentxgcore}. Offline work evaluates intent extraction, semantic routing, memory, and NWDAF tool calls \cite{mekrache2026genai_ibn_6g,kuo2026mosaic,ameur2026agentic_nwdaf,manias2024intent_extraction_5gc,manias2024semantic_routing}. Evaluated and implementation evidence reaches cross-domain OSS actions, catalog-backed service orders, procedure-trace analytics, configuration recommendation, intent assurance, and UPF/slice lifecycle control \cite{ksentini2026dmo_gpt,tranoris2026intent_cocreation_naas,haichour2025oss_gpt,park2024llm_trace_analytics_core,zhang2024knowledge_intent_5gc,pacheco2024intent_drift,karim2026multi_upf_agent,tornyai2022intent_upf_kubernetes,abbas2021nwdaf_slice_lifecycle}. This is meaningful progress, but the action surfaces remain disconnected: none spans typed user/session intent, multi-NF mobility/session action, RAN feasibility, rollback, and outcome trace. The claim is refutable: one system that ingests semantic user/session intent, emits a typed action across more than one 5GC control surface, negotiates RAN feasibility before execution, and records a rollback-capable outcome trace would falsify it, whether or not it uses generative components. The per-source rationale behind each classification is documented in the Supplementary Material.

\begin{figure}[t]
  \centering
  \sbox{\evidencematuritybox}{\begingroup
\definecolor{tnsmblue}{RGB}{68,119,170}
\definecolor{tnsmorange}{RGB}{238,136,68}
\input{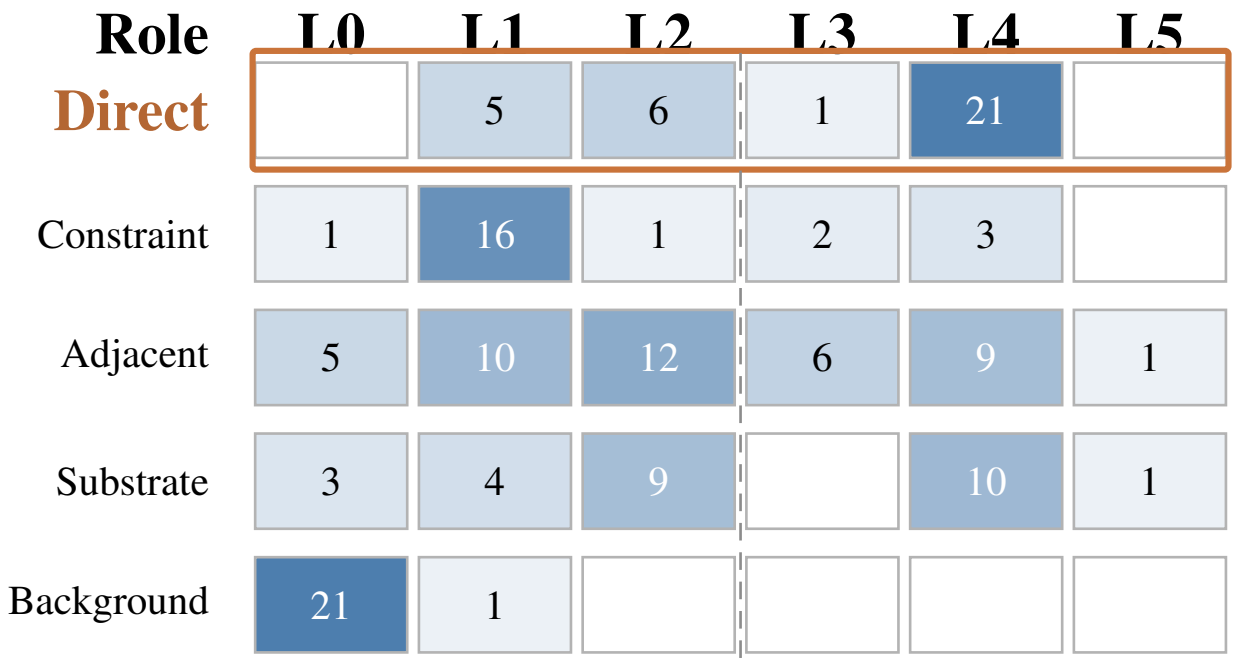}

\newcommand{\evidencecell}[5]{%
  \node[
    draw=black!30,
    line width=0.45pt,
    fill=tnsmblue!#4,
    text=#5,
    minimum width=9.1mm,
    minimum height=5.7mm,
    inner sep=0pt
  ] at (#1,#2) {\ifnum#3=0\relax\else#3\fi};%
}

\begin{tikzpicture}[x=0.98cm,y=0.74cm,font=\scriptsize]
  \foreach \x/\label in {0/L0,1/L1,2/L2,3/L3,4/L4,5/L5} {
    \node[font=\bfseries] at (\x,4.62) {\label};
  }
  \node[anchor=east,font=\bfseries] at (-0.62,4.62) {Role};

  \foreach \y/\label in {3/Constraint,2/Adjacent,1/Substrate,0/Background} {
    \node[anchor=east] at (-0.62,\y) {\label};
  }
  \node[anchor=east,font=\bfseries,text=tnsmorange!75!black] at (-0.62,4) {Direct};

  \evidencecell{0}{4}{\DirectLzero}{\DirectLzeroShade}{\DirectLzeroText}
  \evidencecell{1}{4}{\DirectLone}{\DirectLoneShade}{\DirectLoneText}
  \evidencecell{2}{4}{\DirectLtwo}{\DirectLtwoShade}{\DirectLtwoText}
  \evidencecell{3}{4}{\DirectLthree}{\DirectLthreeShade}{\DirectLthreeText}
  \evidencecell{4}{4}{\DirectLfour}{\DirectLfourShade}{\DirectLfourText}
  \evidencecell{5}{4}{\DirectLfive}{\DirectLfiveShade}{\DirectLfiveText}

  \evidencecell{0}{3}{\ConstraintLzero}{\ConstraintLzeroShade}{\ConstraintLzeroText}
  \evidencecell{1}{3}{\ConstraintLone}{\ConstraintLoneShade}{\ConstraintLoneText}
  \evidencecell{2}{3}{\ConstraintLtwo}{\ConstraintLtwoShade}{\ConstraintLtwoText}
  \evidencecell{3}{3}{\ConstraintLthree}{\ConstraintLthreeShade}{\ConstraintLthreeText}
  \evidencecell{4}{3}{\ConstraintLfour}{\ConstraintLfourShade}{\ConstraintLfourText}
  \evidencecell{5}{3}{\ConstraintLfive}{\ConstraintLfiveShade}{\ConstraintLfiveText}

  \evidencecell{0}{2}{\AdjacentLzero}{\AdjacentLzeroShade}{\AdjacentLzeroText}
  \evidencecell{1}{2}{\AdjacentLone}{\AdjacentLoneShade}{\AdjacentLoneText}
  \evidencecell{2}{2}{\AdjacentLtwo}{\AdjacentLtwoShade}{\AdjacentLtwoText}
  \evidencecell{3}{2}{\AdjacentLthree}{\AdjacentLthreeShade}{\AdjacentLthreeText}
  \evidencecell{4}{2}{\AdjacentLfour}{\AdjacentLfourShade}{\AdjacentLfourText}
  \evidencecell{5}{2}{\AdjacentLfive}{\AdjacentLfiveShade}{\AdjacentLfiveText}

  \evidencecell{0}{1}{\SubstrateLzero}{\SubstrateLzeroShade}{\SubstrateLzeroText}
  \evidencecell{1}{1}{\SubstrateLone}{\SubstrateLoneShade}{\SubstrateLoneText}
  \evidencecell{2}{1}{\SubstrateLtwo}{\SubstrateLtwoShade}{\SubstrateLtwoText}
  \evidencecell{3}{1}{\SubstrateLthree}{\SubstrateLthreeShade}{\SubstrateLthreeText}
  \evidencecell{4}{1}{\SubstrateLfour}{\SubstrateLfourShade}{\SubstrateLfourText}
  \evidencecell{5}{1}{\SubstrateLfive}{\SubstrateLfiveShade}{\SubstrateLfiveText}

  \evidencecell{0}{0}{\BackgroundLzero}{\BackgroundLzeroShade}{\BackgroundLzeroText}
  \evidencecell{1}{0}{\BackgroundLone}{\BackgroundLoneShade}{\BackgroundLoneText}
  \evidencecell{2}{0}{\BackgroundLtwo}{\BackgroundLtwoShade}{\BackgroundLtwoText}
  \evidencecell{3}{0}{\BackgroundLthree}{\BackgroundLthreeShade}{\BackgroundLthreeText}
  \evidencecell{4}{0}{\BackgroundLfour}{\BackgroundLfourShade}{\BackgroundLfourText}
  \evidencecell{5}{0}{\BackgroundLfive}{\BackgroundLfiveShade}{\BackgroundLfiveText}

  \draw[tnsmorange!85!black,line width=1.05pt,rounded corners=0.6pt]
    (-0.48,3.52) rectangle (5.48,4.48);
  \draw[black!45,densely dashed,line width=0.45pt]
    (2.50,-0.43) -- (2.50,4.48);

  \pgfresetboundingbox
  \path[use as bounding box] (-1.90,-0.55) rectangle (5.65,4.95);
\end{tikzpicture}
\endgroup}
  \resizebox{\columnwidth}{!}{\usebox{\evidencematuritybox}}
  \caption{Distribution of 148 sources by evidence role and maturity. Direct evidence has expanded at L4, but no Direct source reaches L5 or an end-to-end typed mobility/session loop.}
  \label{fig:evidence-maturity-map}
\end{figure}

\noindent\textbf{Finding 2: implementation maturity is rising, but L5 Direct evidence is absent.}
Figure~\ref{fig:evidence-maturity-map} shows that 66 sources (44.6\%) remain at L0--L1. Of 54 L3--L5 sources, 22 are Direct: one is L3 and 21 are L4; no Direct source reaches L5. Higher-maturity non-Direct work supplies RAN systems, assurance mechanisms, observability, fault-remediation benchmarks, and core-state substrates \cite{elkael2026agentran_agentic_ran,khan2026prism_mobile_core,tranoris2026operaid,kim2026kg_failure_localization_5gc,wang2023log_anomaly_5gc}. Validation mechanisms also mature through symbolic guardrails, verifier feedback, conflict checks, and explainable corrective pipelines \cite{chouman2026reliable_intent_validation,wang2026artanis,kafetzakis2025sixg_accord,ksentini2025xai_llm_zsm}. The evidence gap is therefore no longer implementation in general; it is integrated, typed semantic mobility/session control under live operational authority.

\noindent\textbf{Finding 3: management coverage is lifecycle-fragmented.}
IBN and orchestration work is strongest for intent ingestion, decomposition, provisioning, and configuration. Application-aware RAG and SLA reasoning improve translation and assurance \cite{benzaid2026rag_intent_reasoning,mohamed2026scaler}; configuration systems add multi-vendor validation, safe edge tools, and executable software-defined networking (SDN) benchmarks \cite{yang2026multivendor_intent_configuration,gkonis2026edgent,yang2025netintent}. 3GPP/ETSI sources constrain procedures, analytics, slicing, and closed-loop management; NWDAF work supplies state and assurance signals; and RAN systems supply feasibility feedback. Much weaker coverage exists for end-to-end SLA/SLO/KPI translation, conflict resolution across service and network objectives, operator accountability, rollback evidence, and lifecycle transitions from request to provisioning, assurance, repair, and termination. Integration with OSS and business support systems (BSS), service management and orchestration (SMO/MANO), policy governance, authorization, signaling overhead, compute cost, and multi-agent scalability remains fragmented across separate implementations.

\noindent\textbf{Finding 4: the publication and claim-use boundary remains material.}
Of the 33 Direct sources, 29 are peer-reviewed articles, three are preprints, and one is a doctoral thesis. The archival Direct surface is therefore substantially stronger than in the earlier snapshot, but publication status does not erase action-surface gaps: implementation, validation, and performance claims remain tied to recorded full-text locations, and preprints are not promoted into deployment evidence.

\begin{table*}[t]
  \centering
  \caption{Nearest-neighbour Direct systems at L4 implementation maturity. Each reaches a real action surface; none spans typed user/session intent, multi-NF mobility/session action, RAN feasibility, rollback, and outcome trace. The full per-system comparison and the classification rationale for all 33 Direct sources appear in the Supplementary Material.}
  \label{tab:direct-system-comparison}
  \scriptsize
  \begin{tabular}{L{0.17\textwidth}L{0.25\textwidth}L{0.22\textwidth}L{0.28\textwidth}}
    \toprule
    System & Action Surface Reached & Validation / Assurance & Missing for the Typed Loop \\
    \midrule
    AgentXGCore \cite{merces2026agentxgcore} & Plans, critiques, and executes core-management tasks through existing APIs. & Scenario success; architectural safety boundary. & No standardized end-to-end mobility/session action contract. \\
    Multi-UPF closed loop \cite{karim2026multi_upf_agent} & Detects gray failure and relocates traffic to another anchor UPF. & Mean opinion score (MOS) recovery, relocation time, packet loss. & Fixed-threshold trigger, single action, no rollback or abstention. \\
    AGORA \cite{moreira2026agora} & Telemetry query followed by bounded UPF target migration. & Policy threshold and deterministic oracle. & Energy-aware steering, not session lifecycle across NFs. \\
    IntentWeave \cite{ghebache2026intentweave} & Decomposes, negotiates, activates, and assures multi-domain configurations. & Feasibility negotiation and configuration validity. & No typed AMF/SMF validation or rollback trace. \\
    DMO-GPT \cite{ksentini2026dmo_gpt} & Plans and executes coordinated API calls across OSS domains. & Plan validity, execution success, latency. & No typed core-NF mobility/session contract. \\
    NWDAF closed loop \cite{ardestani2026nwdaf_closed_loop} & Standards-constrained procedures and analytics-to-policy control. & Procedure admissibility and policy enforcement. & No translation from semantic user/session intent. \\
    Test-driven orchestration \cite{tranoris2026agentic_testdriven_orchestration} & Intent translation, orchestration, assurance, and repair. & Pre-provisioning SLO/SLA tests; deterministic actuation. & Catalog-driven service actuation, not AMF/SMF session actions. \\
    Intent-drift assurance \cite{pacheco2024intent_drift} & Generates assurance policy and triggers corrective actions. & Intent conformance and drift detection. & Generic management policies, not typed 5GC contracts. \\
    \midrule
    \textit{Target profile} & Typed mobility/session actions across AMF, SMF, PCF, NWDAF, and UPF. & Policy, standards, RAN feasibility, blast radius, rollback. & Defines the composition gap. \\
    \bottomrule
  \end{tabular}
\end{table*}

Table~\ref{tab:direct-system-comparison} makes that boundary inspectable for the eight nearest-neighbour Direct systems at L4 maturity. Table~\ref{tab:evidence-pool-reading} summarizes the ten coded streams. Counts come from the complete public matrix rather than from citation frequency; a source appears in one primary stream even when it informs several layers.

\begin{table*}[t]
  \centering
  \caption{Quantitative stream summary from the complete current-snapshot evidence matrix.}
  \label{tab:evidence-pool-reading}
  \tiny
  \begin{tabular}{L{0.20\textwidth}C{0.04\textwidth}L{0.20\textwidth}L{0.18\textwidth}L{0.30\textwidth}}
    \toprule
    Technical Stream & $N$ & Primary Evidence Role & Maturity Signal & Evidence-Derived Finding \\
    \midrule
    Agentic AI and core architecture & 16 & Agent loops, core/service orchestration. & 6 Direct; 3 at L3--L5. & Core placement and execution are clearer; standardized authority boundaries remain open. \\
    Intent-based network/service management & 26 & Intent lifecycle, translation, provisioning, assurance. & 17 Direct; 15 at L3--L5. & Strongest implementation stream, but actions remain fragmented across OSS, services, configurations, and assurance. \\
    5GC, NWDAF, ZSM, and standards & 34 & Procedure, analytics, policy, and lifecycle constraints. & 9 Direct; 19 Constraint; 17 at L3--L5. & Core state and bounded actions are evaluated; a unified multi-NF session contract remains absent. \\
    RAN-Core coordination & 4 & RAN feasibility, execution, and feedback. & All L3--L5; one L5. & Highest-maturity agentic evidence is RAN-side and needs explicit feasibility contracts. \\
    Trust, grounding, and safe tools & 15 & RAG/KG, policy checks, safe tool use, action validation. & 1 Direct; 2 Constraint; 6 at L3--L5. & Verification and conflict evidence is stronger, but weakly coupled to mobility/session actions. \\
    Digital twins, simulators, and testbeds & 14 & Repeatable and isolated evaluation substrates. & 7 at L3--L5. & Mature infrastructure exists, but is rarely connected to semantic 5GC episodes. \\
    GenAI and telecom-management background & 10 & Knowledge, diagnosis, generation, and operations support. & All L0--L1. & Establishes capability breadth without evidence of bounded core control. \\
    Multimodal/generative SemCom & 10 & Semantic artifacts, tokens, reconstruction, QoE context. & No L3--L5 control evidence. & Defines rich semantic inputs, not mobility/session action surfaces. \\
    6G and telecom-agent benchmarks & 11 & Knowledge, reasoning, workflow, tool, and configuration evaluation. & 2 at L3--L5. & Execution-grounded diagnosis improves, but typed semantic-core outcomes remain absent. \\
    Application-driven 6G demands & 8 & QoE, mobility, safety, privacy, and locality requirements. & All L0--L1. & Motivates semantic constraints without demonstrating a standardized application-to-core interface. \\
    \bottomrule
  \end{tabular}
\end{table*}

\noindent The literature supplies strong ingredients but distributes them across incompatible action surfaces and maturity levels. The missing research object is not another general-purpose agent; it is a standards-bounded interface through which application meaning becomes a validated management proposal, with explicit lifecycle state, authority, feasibility, cost, rollback, and outcome evidence.

\section{Architectures for User-Intent-Aware Core Management}

\subsection{Reference Architecture and Design Principles}

Finding~1 shows why a reference architecture is still needed: the 33 Direct sources cover useful but disconnected action surfaces rather than one typed semantic-core loop. The architecture synthesized here and the action schema are therefore paired artifacts: Fig.~\ref{fig:agentic-semantic-core-architecture} shows the system-level semantic-management architecture---intent sources, intent interface, semantic state builder, core orchestration agent, specialist agents, grounding/safety layer, execution tools, and monitoring/reflection--- while Table~\ref{tab:semantic-action-grammar} and Fig.~\ref{fig:semantic-action-grammar-flow} turn that architecture into typed objects that can be checked before execution.

This architecture should not replace deterministic core functions with an LLM. The agentic layer sits above or alongside network functions and orchestration interfaces: it interprets semantic intent, constructs state, proposes actions, validates them, and invokes controlled tools or APIs. Semantic core management therefore needs a decision layer that is semantically aware but still bound by deterministic interfaces, typed contracts, and policy-constrained execution grounded in 3GPP core architecture, procedures, and NWDAF-style analytics \cite{threegpp2026ts23501,threegpp2026ts23502,threegpp2026ts23288}.

The implementation labels in Fig.~\ref{fig:agentic-semantic-core-architecture} denote bounded roles, not mandatory mechanisms. A Vector Store can retrieve standards, policies, telemetry summaries, and validated traces for RAG, but does not replace KG constraints or deterministic checks. Short-term Session Memory holds active session state, QoE, telemetry, and recent actions; Long-term Operational Memory retains validated outcomes, rollback history, and recurring patterns under auditable retention. CoT, ToT, and GoT are optional planning scaffolds for decomposition, comparison, or repair. None is an execution-safety guarantee: safety depends on typed actions, validation contracts, authorized tools, rollback, and audit \cite{jiang2026future_intelligent_communications,li2025agentic_ai_core,vijay2025graphsymbolic_gspec}.

The architecture follows six design principles. The action surface should include core mobility/session actions, not only text, service descriptors, or RAN actions. Semantic state must precede action generation. Candidate actions must match typed contracts with preconditions and rollback options. Core decisions must be checked against RAN feasibility. Policy, freshness, blast radius, privacy, and feasibility checks must precede execution. Outcomes must be monitored against the original intent so that failures trigger repair, rollback, abstention, or human escalation. These principles synthesize LAM/Agentic AI components \cite{jiang2026future_intelligent_communications}, Agentic-AI Core workflows \cite{li2025agentic_ai_core}, IBN/ZSM assurance \cite{mekrache2026genai_ibn_6g,jiang2026agenticaiempoweredintentbased,etsi2019zsm002}, G-SPEC-style validation \cite{vijay2025graphsymbolic_gspec}, and RAN-side feedback patterns \cite{elkael2026agentran_agentic_ran,habib2026reimagining_ran_hodt,hu2026reflection_driven_agentic_ran}.

For network/service management, the loop follows an explicit lifecycle: intent acquisition $\rightarrow$ service-order translation $\rightarrow$ provisioning $\rightarrow$ assurance $\rightarrow$ repair or rollback $\rightarrow$ termination. Proposals originating from OSS/BSS, SMO/MANO, applications, or operator interfaces should carry a service/session identifier, lifecycle phase, delegated authority, SLA/SLO/KPI target, assurance condition, and accountable owner. Distributed agents also add signaling, synchronization, inference cost, stale-state risk, and authority conflict. Scalability must therefore be measured as an operational cost rather than inferred from modularity \cite{etsi2019zsm002,etsi2021zsm003,etsi2021zsm00901,brodimas2025agentic_ai_orchestration,ferrag2026sixg_needs_agents}.

The architecture should avoid a single all-purpose agent. A practical semantic core-management system would include an intent agent, semantic-state agent, core orchestration agent, mobility agent, session agent, edge/UPF agent, policy and privacy agent, RAN coordinator, safety validator, and reflection agent. This structure borrows the decomposition style of AgentRAN and H-ODT RAN but moves the central action surface to core mobility/session control \cite{elkael2026agentran_agentic_ran,habib2026reimagining_ran_hodt}.

The candidate action surface is narrower than generic network automation. It includes session adaptation, mobility support, user-plane and edge/UPF adaptation, RAN coordination, assurance actions, safety actions such as reject/repair/rollback/abstain/escalate, and reflection actions that update traces or memory. Each class must expose validation needs: policy compliance, QoE impact, RAN feasibility, handover risk, latency and UPF load, telemetry freshness, blast radius, privacy scope, rollback, and auditability.

At the 5GC boundary, these classes should be mapped to concrete but still bounded control surfaces: AMF-facing mobility context and reachability state, SMF-facing PDU session and QoS-flow adaptation, PCF-facing policy constraints, NWDAF-facing analytics and freshness evidence, UPF-facing path or edge-affinity changes, and RAN-facing feasibility requests. The schema does not imply that an agent directly mutates these functions. It requires each candidate proposal to identify the target function or tool, its admissible parameters, the standards or policy checks that apply, and the rollback or escalation path before any execution.

\subsection{The Semantic Action Interface \texorpdfstring{\(\mathcal{G}_{\mathrm{sem}}\)}{Gsem}}

The preceding architecture discussion and action-surface examples motivate an evidence-derived semantic action interface. Rather than adding another free-form prompting interface, the schema connects four typed objects before execution and one evidence object after execution: intent, semantic state, candidate action, validation contract, and outcome trace. This is a survey-level interface synthesis, not a replacement for 3GPP procedures. Its purpose is to constrain agent outputs so that generated mobility/session plans can be checked against 5GS architecture, procedure, policy, and analytics constraints before any tool invocation \cite{threegpp2026ts23501,threegpp2026ts23502,threegpp2026ts23288}. Table~\ref{tab:semantic-action-grammar} ties each object to a control-loop role and to the literature or standards stream that motivates it.

\begin{table*}[t]
  \centering
  \caption{Semantic action interface schema: the role of each typed object in the control loop and the evidence that anchors it. Object fields are shown in Fig.~\ref{fig:semantic-action-grammar-flow}.}
  \label{tab:semantic-action-grammar}
  \scriptsize
  \begin{tabular}{L{0.16\textwidth}L{0.34\textwidth}L{0.42\textwidth}}
    \toprule
    Schema Object & Role in the Control Loop & Anchoring Evidence \\
    \midrule
    Intent object & Converts natural-language, application, service, user, or operator goals into a decision contract. & IBN and GenAI-for-IBN motivate intent lifecycles and translation, but need user/session specialization \cite{clemm2022rfc9315_ibn,mekrache2026genai_ibn_6g,jiang2026agenticaiempoweredintentbased}. \\
    Semantic state object & Determines whether the intent is actionable and what evidence is missing or stale. & 5GC and NWDAF standards define the state vocabulary and analytics exposure; RAN systems motivate feasibility feedback \cite{threegpp2026ts23501,threegpp2026ts23288,elkael2026agentran_agentic_ran}. \\
    Candidate action object & Turns semantic planning into a bounded executable proposal instead of plain text. & Agentic-AI Core and Agentic AI tutorials motivate planners, tools, memory, and sandboxed tool use; 3GPP procedures constrain action admissibility \cite{jiang2026future_intelligent_communications,li2025agentic_ai_core,threegpp2026ts23502}. \\
    Validation contract & Approves, repairs, rejects, abstains, rolls back, or escalates before execution. & G-SPEC, trustworthy RAG, GraphRAG, safe-agent testing, and digital twins motivate explicit grounding and pre-execution validation \cite{vijay2025graphsymbolic_gspec,ni2025trustworthy_rag_survey,peng2024graphrag_survey,naihin2023testing_agents_safely,raza2025network_digital_twin_survey}. \\
    Outcome trace & Closes the loop for monitoring, reflection, benchmark reporting, and future memory updates. & RAN-side agentic systems and network-digital-twin testbeds show why closed-loop outcomes, traces, and repeatable validation are needed \cite{habib2026reimagining_ran_hodt,hu2026reflection_driven_agentic_ran,bonati2023openran_gym,polese2024colosseum_open_ran_digital_twin}. \\
    \bottomrule
  \end{tabular}
\end{table*}

Table~\ref{tab:gsem-framework-comparison} makes the novelty boundary explicit. \(\mathcal{G}_{\mathrm{sem}}\) does not replace MAPE-K, RFC~9315, ETSI ZSM, or 3GPP intent-driven management; it specializes their loop, lifecycle, and management abstractions into typed artifacts at the semantic 6G Core decision boundary.

\begin{table*}[t]
  \centering
  \caption{Relation of the evidence-derived semantic action interface to established management frameworks. \(\mathcal{G}_{\mathrm{sem}}\) specializes rather than replaces them.}
  \label{tab:gsem-framework-comparison}
  \scriptsize
  \setlength{\tabcolsep}{3pt}
  \begin{tabular}{L{0.105\textwidth}L{0.135\textwidth}L{0.17\textwidth}L{0.15\textwidth}L{0.145\textwidth}L{0.20\textwidth}}
    \toprule
    Framework & Primary Abstraction & Typed Decision Artifacts & Validation / Assurance & Closure Semantics & Semantic-Core Boundary \\
    \midrule
    MAPE-K \cite{kephart2003vision_autonomic_computing} & Feedback loop over monitored state and shared knowledge. & Monitor, analyse, plan, and execute stages; action/state schemas remain system-specific. & Analysis, planning, policy, and knowledge govern adaptation. & Monitoring closes the loop; rollback is not a generic first-class object. & General autonomic loop without typed 5GC session actions or RAN-Core feasibility contracts. \\
    RFC~9315 IBN \cite{clemm2022rfc9315_ibn} & Declarative intent lifecycle and fulfillment outcome. & Intent and fulfillment abstractions; executable state/action types are implementation-specific. & Feasibility, conflict handling, assurance, and compliance. & Intent update, withdrawal, and assurance; action-level rollback traces are not explicit. & Lifecycle precursor, but not an NF-targeted mobility/session action contract. \\
    ETSI ZSM \cite{etsi2019zsm002,etsi2021zsm00901} & Cross-domain service and network closed-loop automation. & Services, data, policies, and closed-loop components; action schemas remain domain-specific. & Governance and assurance through ZSM services and policies. & Outcome monitoring is supported; rollback remains implementation-specific. & Cross-domain framework without an explicit typed semantic-core decision boundary. \\
    3GPP TS~28.312 \cite{threegpp2024ts28312} & Intent-driven management services and expectations. & Intent expectations, targets, and service operations; NF actions remain procedure-specific. & Intent feasibility, fulfillment, and assurance within management services. & Lifecycle operations are defined; action rollback and outcome traces are not unified. & Standards vocabulary and constraints, not an agent-facing AMF/SMF/PCF/NWDAF/UPF contract. \\
    \(\mathcal{G}_{\mathrm{sem}}\) (this survey) & Decision episode from semantic intent to bounded core action. & Explicit \(I,S,A,V,O\) objects with target, authority, preconditions, and evidence. & Pre-execution policy, freshness, authority, privacy, and RAN-feasibility contract. & Reject, repair, abstain, escalate, rollback, and auditable outcome are explicit. & Evidence-derived comparison interface for typed mobility/session episodes; not a standard or new control theory. \\
    \bottomrule
  \end{tabular}
\end{table*}

\begin{figure*}[t]
  \centering
  \includegraphics[width=\textwidth]{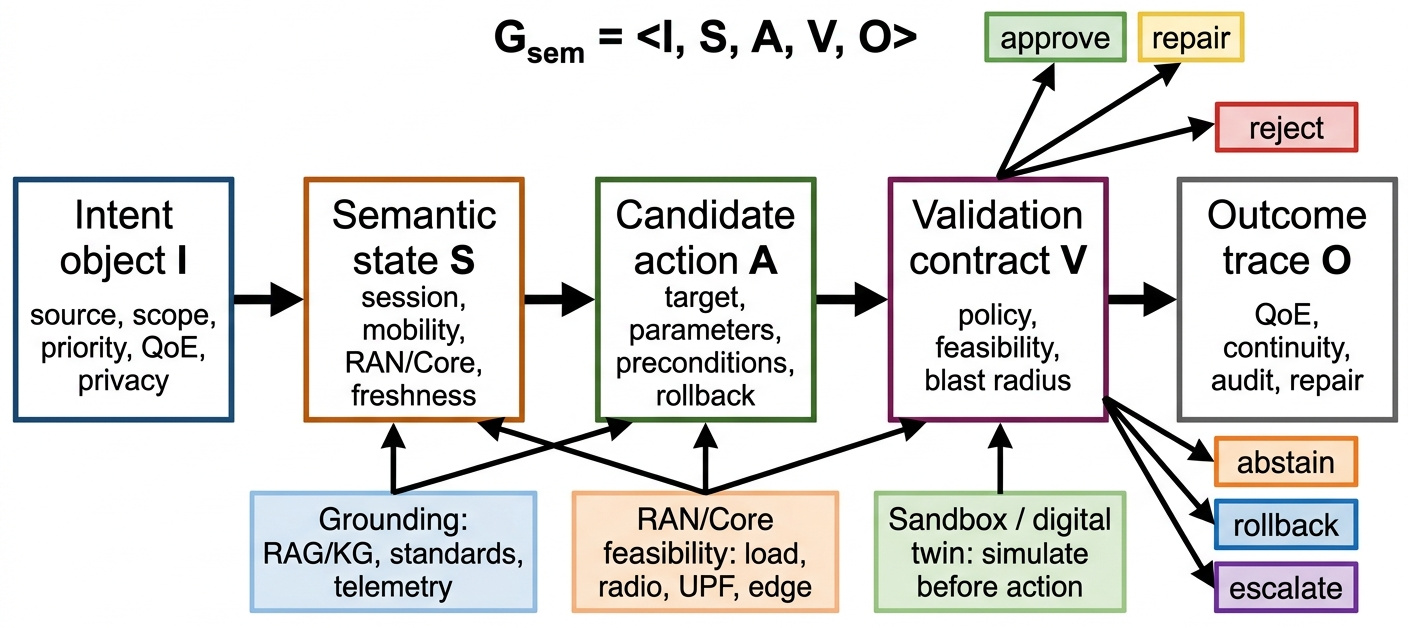}
  \caption{Typed-object view of the semantic action interface and assurance layers. Grounding informs proposals, while deterministic validation governs approval, repair, rejection, abstention, rollback, or escalation.}
  \label{fig:semantic-action-grammar-flow}
\end{figure*}

The specialization is therefore narrow and inspectable: it exposes the artifacts that must cross a semantic-core boundary, including an authorized tool target, RAN feasibility, rollback, and an outcome trace. Fig.~\ref{fig:agentic-semantic-core-architecture} places those artifacts inside the surrounding knowledge, memory, planner, world-model, validation, and tool-use loop, while Fig.~\ref{fig:semantic-action-grammar-flow} shows their decision order.

\noindent For semantic 6G Core management, a decision episode is represented as
\[
  \mathcal{G}_{\mathrm{sem}}=\langle I,S,A,V,O\rangle ,
\]
where $I$ is an intent object, $S$ is a semantic state object, $A$ is a candidate mobility/session action object, $V$ is a validation contract, and $O$ is an outcome trace. A candidate action is execution-ready only if $A$ is grounded in $S$, satisfies $V$, and records an auditable transition into $O$; otherwise the loop must repair, reject, abstain, roll back, or escalate. This definition is deliberately interface-level: it formalizes what an agentic core-management system must expose for comparison and validation, without prescribing a new 3GPP procedure.

A compact non-executable instance is the request ``keep an AR session stable while the user enters a congested area, allowing bounded degradation of non-critical quality.'' Here, $I$ identifies the session, priority, privacy scope, and allowed degradation; $S$ binds PDU/QoS-flow state to fresh NWDAF, RAN-load, UPF/edge, provenance, and confidence evidence; $A$ proposes QoS/session adaptation, a RAN feasibility request, and optional path adjustment; $V$ checks policy, latency, feasibility, blast radius, authority, and rollback; and $O$ records continuity, QoE, degradation duration, cost, and recovery. Stale analytics, missing authority, infeasible RAN feedback, or absent rollback must yield repair, abstention, or escalation rather than execution. The complete field-level instance and reject/repair triggers are provided in the Supplementary Material.

Semantic core-management decisions should not be executed without RAN feedback. The RAN-Core coordination pattern is a negotiation loop: the core orchestration agent proposes a candidate mobility/session action; the RAN coordinator asks RAN-side agents for feasibility, expected QoE, energy impact, and radio constraints; the RAN side returns feasible alternatives, timing constraints, or rejection reasons; and the core agent either selects a validated plan, repairs the proposal, or abstains. AgentRAN and H-ODT RAN show how RAN-side agents can decompose goals and optimize radio resources \cite{elkael2026agentran_agentic_ran,habib2026reimagining_ran_hodt}, while reflection-driven RAN shows how simulation feedback can support closed-loop improvement \cite{hu2026reflection_driven_agentic_ran}. The core-management architecture should use these systems as collaborators rather than treating RAN as a passive input source.

\noindent A trustworthy core-management architecture keeps deterministic network functions in place and adds a semantic decision layer above them, communicating only through typed contracts and authorized tools. The reusable object is the \(\mathcal{G}_{\mathrm{sem}}=\langle I,S,A,V,O\rangle\) schema: semantic state must precede action, candidate actions must carry preconditions and rollback, and RAN feasibility must be negotiated before execution. Multi-agent decomposition helps only when authority and validation remain explicit rather than hidden inside a prompt.

\section{Trust, Grounding, Safety, and Operational Constraints}

The fragmented Direct evidence exposes a validation gap: grounding and action generation are more common than integrated assurance across the service lifecycle. Trust is therefore an architectural property, not a final add-on. For semantic core management, grounding must progress from telecom knowledge retrieval to network state grounding, tool grounding, typed action schemas, policy validation, sandbox or digital-twin validation, and runtime rollback or abstention.

Network-specific safety evidence remains fragmented. G-SPEC treats generated actions as objects for deterministic validation \cite{vijay2025graphsymbolic_gspec}; Agentic-AI Core contributes toolbox and sandbox roles \cite{li2025agentic_ai_core}; and GenAI-for-IBN and RAN work contributes assurance, monitoring, feedback, simulation, and self-healing patterns \cite{mekrache2026genai_ibn_6g,bano2025cache_rag_oran}. Generic RAG, GraphRAG, hallucination, tool-use, and safe-agent studies provide grounding and risk-control mechanisms \cite{gao2023rag_survey,ni2025trustworthy_rag_survey,peng2024graphrag_survey,huang2025hallucination_survey,qin2023toolllm,naihin2023testing_agents_safely}. These mechanisms become operational safeguards only after specialization to current network state, authorized tools, typed actions, and deterministic policy checks.

GenAI and Agentic AI introduce a different safety problem from conventional network AI. A predictive model may estimate traffic or classify anomalies; an agentic system may interpret intent, call tools, generate executable actions, coordinate with other agents, and close the loop. In semantic core management, generated decisions may affect mobility policy, session continuity, UPF or edge selection, QoE, latency, energy, privacy, and reliability. Broad LLM and network-operations surveys already identify reliability, privacy, explainability, legacy integration, and operational risk as deployment barriers \cite{zhou2025llm_telecommunications_survey,liu2025llm_network_operations_management}. The core-network step is to bind these concerns to typed actions and runtime safeguards.

For semantic core management, failure modes are concrete. A hallucinated action may be non-executable; stale telemetry may invalidate a mobility decision; ambiguous intent may produce the wrong QoE, latency, reliability, privacy, or energy trade-off; over-permissioned tools may broaden the blast radius; cross-agent conflict may create oscillation or failed handover; unsafe optimization may improve one KPI while damaging another; privacy leakage may over-collect user/session context; and weak rollback may prolong service degradation.

This survey distinguishes retrieval support from execution-ready grounding. RAG, KG, and GraphRAG can supply telecom knowledge and provenance, but they become part of a control contract only when connected to current network state, typed actions, authorized tools, deterministic policy checks, rollback, and audit \cite{gao2023rag_survey,peng2024graphrag_survey}. A proposed session adaptation, mobility-policy update, UPF relocation, or RAN coordination request must therefore be checked against user/session state, service and QoE intent, RAN feasibility, core load, UPF/edge availability, slice policy, privacy, authority, and recovery conditions. Intent authentication, state freshness, bounded actions, logged tool calls, outcome monitoring, and repair, abstention, rollback, or escalation are separate assurance gates rather than one prompt-level judgment.

Semantic mobility/session actions need safety over user/session state, but the supporting mechanisms include GenAI/AIOps grounding, RAG/KG, secure orchestration, model governance, RAN-side feasibility checks, energy/QoE feedback, radio-action constraints, multi-agent authority management, zero-touch rollback, and digital-twin or testbed validation before real deployment. Recent work sharpens three operational contracts: assurance-scoped state capture for recovery and audit, cross-vendor tool-trust propagation, and adversarial testing of network-agent tool invocation \cite{erman2026assurance_scoped_reliability,sharma2026agenttoolmo,shayoni2026netinjectbench}. These mechanisms constrain agent behavior, but none substitutes for validating a typed 5GC action against procedure and session state.

Operator accountability adds a management requirement beyond model safety. Every action proposal should identify the requesting principal, delegated authority, policy and model versions, retrieved evidence, approving validator, affected service/session, expected blast radius, and recovery owner. Least-privilege tools, separation of proposal from approval, tamper-evident traces, retention limits, and incident-response hooks are therefore part of the interface contract. Without these controls, a high task score cannot establish that an agent is governable inside OSS/BSS, SMO/MANO, or a regulated service-assurance process.

\noindent Trust must be architectural rather than a final add-on: retrieval and knowledge graphs support reasoning but do not by themselves make an action safe. Execution safety requires deterministic validation of typed actions against policy, standards, RAN feasibility, blast radius, and rollback, with abstention and escalation treated as first-class outcomes. Safety therefore spans the whole system---core, RAN, grounding, orchestration, and digital-twin validation---rather than the core alone.

\section{Evaluation Methods, Benchmarks, and Deployment Evidence}

The maturity/directness inversion in Finding~2 determines the evaluation target: mature RAN, emulator, digital-twin, and testbed evidence should be reused as substrate, but success must be measured on typed semantic-core episodes rather than inferred from adjacent deployment maturity.

\begin{table*}[t]
  \centering
  \caption{Benchmark families and their boundary for semantic 6G Core management. Existing benchmarks cover knowledge, reasoning, workflows, safety, and configuration, but not complete typed mobility/session-control episodes.}
  \label{tab:wireless-agent-benchmarks}
  \scriptsize
  \begin{tabular}{L{0.17\textwidth}L{0.23\textwidth}L{0.18\textwidth}L{0.18\textwidth}L{0.16\textwidth}}
    \toprule
    Benchmark Family & Included Benchmarks & Evaluation Object & Management Relevance & Semantic-Core Boundary \\
    \midrule
    Telecom knowledge and 6G reasoning & TeleQnA, 6G-Bench, and TeleCom-Bench \cite{maatouk2023teleqna,ferrag2026sixg_bench,xiao2026telecom_bench}. & Standards/domain knowledge, uncertainty-aware reasoning, intent understanding, diagnosis, and solution generation. & Supports knowledge grounding and exposes the gap between understanding and reliable action generation. & No typed 5GC action, validation contract, rollback, or outcome trace. \\
    Workflow and tool-integrated wireless agents & WirelessAgent++, WirelessBench, and Telco-GAIA \cite{wirelessagentpp2026,tong2026wirelessbench,khizbullin2026telcogaia}. & Workflow search, tool-required reasoning, resource decisions, and reproducible multimodal trajectories. & Tests agent planning, tool use, catastrophic errors, and service-assurance workflows. & Does not validate mobility/session episodes across AMF, SMF, PCF, NWDAF, and UPF. \\
    Troubleshooting and adversarial safety & TelcoAgent-Bench and NetInjectBench \cite{bariah2026telcoagent_bench,shayoni2026netinjectbench}. & Intent recognition, ordered tool execution, resolution stability, refusal, utility, and prompt-injection robustness. & Supplies operational diagnosis and unsafe-action evaluation patterns. & Troubleshooting and safety traces do not establish core-action correctness or recovery. \\
    Network configuration validation & NetConfBench / IETF LLM-agent draft \cite{cui2025netconfbench}. & Reasoning quality, command accuracy, and emulator-tested functional correctness. & Specifies command-level validation through an agent--network interface (Internet-Draft). & Configuration correctness is not wireless mobility/session semantics or RAN-Core feasibility. \\
    \bottomrule
  \end{tabular}
\end{table*}

\begin{table*}[t]
  \centering
  \caption{Task-card blueprint: what semantic core-management episodes should test.}
  \label{tab:benchmark-task-cards}
  \scriptsize
  \begin{tabular}{L{0.15\textwidth}L{0.22\textwidth}L{0.18\textwidth}L{0.21\textwidth}L{0.16\textwidth}}
    \toprule
    Task Card & Input Stressor $(I,S)$ & Required Action $(A)$ & Validation Contract $(V)$ & Outcome / Failure Isolated $(O)$ \\
    \midrule
    AR mobility under congestion & AR/XR session intent, mobility into a congested area, RAN load, UPF/edge load, and QoS-flow state. & Session or QoS adaptation, RAN feasibility request, and optional UPF/edge path adjustment. & Policy, QoE/latency bound, RAN feasibility, rollback, and blast radius. & Session continuity, latency, degradation duration; isolates state, action, and validation failures. \\
    Stale NWDAF telemetry & User/session intent with outdated NWDAF analytics or missing telemetry freshness. & Refresh analytics, choose a low-risk proposal, abstain, or escalate. & Freshness threshold, provenance, confidence, and policy compliance. & Unsafe-action avoidance and correct abstention; isolates grounding and freshness failures. \\
    UPF or edge relocation under load & Edge affinity, UPF load, changing mobility path, and service latency requirement. & Propose UPF/path or edge-affinity adaptation with timing and rollback. & Session continuity, path-change cost, UPF load, latency, and rollback evidence. & Continuity and latency under path change; isolates core-action validity failures. \\
    RAN feasibility rejection & Core-side candidate action plus RAN-side rejection or constrained alternatives. & Repair proposal, select feasible alternative, degrade non-critical flow, abstain, or escalate. & RAN feasibility, QoE impact, policy constraints, and alternative ranking. & Successful repair or safe refusal; isolates RAN-Core coordination failures. \\
    QoE-energy-policy conflict & Conflicting QoE, energy, privacy, and policy constraints. & Generate bounded trade-off proposal with explicit conflict markers and escalation rule. & Policy/privacy compliance, allowed degradation, energy/QoE trade-off, and human escalation. & Conflict handling and auditability; isolates objective-conflict and safety-boundary failures. \\
    \bottomrule
  \end{tabular}
\end{table*}

Figure~\ref{fig:evidence-maturity-map} exposes an uneven ladder. Agentic-AI Core provides a core architecture seed \cite{li2025agentic_ai_core}; IBN work evaluates translation and provisioning \cite{mekrache2026genai_ibn_6g,jiang2026agenticaiempoweredintentbased}; OpenSlice adds test-driven service actuation \cite{tranoris2026agentic_testdriven_orchestration}; and NWDAF work spans natural-language analytics selection and implemented analytics-to-policy loops \cite{daniel2026llm_enabled_nwdaf,ardestani2026nwdaf_closed_loop}. G-SPEC validates proposed actions \cite{vijay2025graphsymbolic_gspec}, while RAN systems provide higher-maturity adjacent evidence \cite{hu2026reflection_driven_agentic_ran,habib2026reimagining_ran_hodt,elkael2026agentran_agentic_ran}. Digital twins and testbeds offer repeatable substrates \cite{raza2025network_digital_twin_survey,bonati2023openran_gym,polese2024colosseum_open_ran_digital_twin}, but rarely cover a complete semantic service-management episode.

\begin{table*}[t]
  \centering
  \caption{Reported results for Direct systems whose full texts were verified for this survey. The evaluated objects and units do not align, so the column entries are not comparable with one another; that incomparability is the finding. Where an end-to-end decision time is reported at all, it falls between seconds and minutes.}
  \label{tab:reported-results}
  \scriptsize
  \begin{tabular}{L{0.17\textwidth}L{0.20\textwidth}L{0.32\textwidth}L{0.23\textwidth}}
    \toprule
    System & Evaluated Object & Reported Result & Reported End-to-End Time \\
    \midrule
    Multi-UPF closed loop \cite{karim2026multi_upf_agent} & Anchor-UPF relocation on free5GC under injected loss. & MOS restored from 2.00 to 3.50; loss reduced from 18.7--47.4\% to 6.5--9.0\%. & 6.94--9.23 s total loop (detection 4.51--6.04 s; Packet Forwarding Control Protocol (PFCP) application 1.42--3.20 s). \\
    IntentWeave \cite{ghebache2026intentweave} & Multi-agent intent decomposition, negotiation, and activation. & Conformance score up to 0.79 on a 0.5/1.0 scale; p95 latency 36.2--52.2 s at concurrency 10. & 9.4--23.3 s full pipeline, depending on model. \\
    DMO-GPT \cite{ksentini2026dmo_gpt} & Cross-domain OSS API planning against golden paths. & Exact-match 60\%; accuracy above 0.80 at golden-path length 7; USD 0.175 per request. & Under 80 s for golden paths up to 7. \\
    Intent-drift assurance \cite{pacheco2024intent_drift} & LLM-generated assurance policies with a corrective loop. & Service probed at 1 min intervals; drift-triggered correction. & Policy generation about 7 min (fulfilment) and 1.5 min (assurance). \\
    AgentXGCore \cite{merces2026agentxgcore} & UPF scaling and user distribution against a 25 MB/s downlink intent. & Execution time, downlink throughput, and round-trip time (RTT) compared across six LLMs. & Reported graphically only; no tabulated values. \\
    Test-driven orchestration \cite{tranoris2026agentic_testdriven_orchestration} & Model comparison for intent-to-order sessions. & Qualitative capability comparison; several models failed to complete a session. & Interactive session durations of 4--5 min, not system latency. \\
    \bottomrule
  \end{tabular}
\end{table*}

Table~\ref{tab:reported-results} collects what the verified Direct systems report. No two rows share an evaluated object or a unit---mean opinion score, exact-match rate, an authored conformance scale, cost per request, wall-clock policy-generation time---and one system reports only plots. Without a shared episode definition each system reports against its own surface, so the literature cannot be ranked and progress cannot be tracked across systems.

The same column carries a second finding. Every system reporting an end-to-end decision time reports seconds to minutes: 6.94--9.23 s for a user-plane relocation, 9.4--23.3 s for an intent pipeline, under 80 s for cross-domain planning, and minutes for policy generation. 5GS mobility and session procedures are budgeted in milliseconds. This does not make agentic control infeasible, but it places the semantic decision layer at a slower tier than the procedures it governs: it should shape policy, pre-compute candidate actions, and authorize bounded envelopes that deterministic functions execute at procedure speed. Evaluation of \(\mathcal{G}_{\mathrm{sem}}\) must therefore report decision latency against the timescale of the target action surface.

The required evidence is an operator-governable trace from intent authentication through state construction, action admissibility, RAN-Core and service feasibility, tool invocation, provisioning, assurance, repair, rollback, and closure. It must connect service outcomes to management-plane costs. This episode-level requirement separates model accuracy from a bounded semantic-core closed loop.

\subsection{Emerging 6G and Telecom Agent Benchmarks}

The benchmark families in Table~\ref{tab:wireless-agent-benchmarks} cover telecom knowledge, reasoning, multimodal tool use, workflows, troubleshooting, adversarial safety, and configuration. They do not yet evaluate typed semantic 6G Core mobility/session loops with RAN-Core feasibility, validation contracts, rollback, and outcome traces. The table therefore answers what existing benchmarks test; Table~\ref{tab:benchmark-task-cards} defines what semantic-core episodes should test; and the supplementary metric taxonomy defines how to measure them. The task cards instantiate Table~\ref{tab:semantic-action-grammar} and localize failures across the control loop.

Episodes should be measured along seven non-interchangeable dimensions: semantic fidelity, action validity, network outcome, user/QoE outcome, cost and efficiency, safety and recovery, and robustness/auditability. This prevents a high intent-classification score from masking invalid actions, poor session outcomes, excessive signaling/model cost, failed rollback, or missing evidence traces. The complete metric-to-failure taxonomy is provided in the Supplementary Material.

A credible benchmark should include rule-based IBN, direct LLM prompting, RAG-only, KG/policy-only, non-agentic ML, RAN-only, core-only, and human/operator-assisted baselines. Scenario families should stress mobility under load, session continuity, conflicting intents, incomplete telemetry, edge affinity, multi-agent disagreement, safety violations, drift, degradation, and emergency cases. GenAI-based signaling-data generation can supply protocol-test inputs, but does not replace action-loop evaluation \cite{tothfalusi2024genai_test_data}. The goal is not another knowledge benchmark, but a failure-localizing evaluation loop for \(\mathcal{G}_{\mathrm{sem}}\).

\section{Open Research Challenges and Roadmap}

Finding~3 makes the roadmap a lifecycle-integration problem rather than a request for another generic agent. The field has strong ingredients---GenAI and LLM surveys, LAM-to-Agentic-AI architectures, IBN pipelines, Agentic-AI Core designs, RAN-side agents, simulation-in-the-loop workflows, graph-symbolic safety, and digital-twin substrates---but they are not yet integrated around semantic 6G Core management.

\noindent\textbf{Intent and state formalization.}
Existing intent-based and agentic networking work usually starts from operator, service, or slice-level intent \cite{mekrache2026genai_ibn_6g,jiang2026agenticaiempoweredintentbased}. Semantic core management needs a user/session-centric object covering source, scope, priority, service target, mobility context, continuity, QoE, reliability or latency bounds, privacy, conflicts, uncertainty, and optional multimodal summaries. Its semantic state must also encode freshness, provenance, confidence, NWDAF-grounded analytics, RAN/Core load, policy, and missing evidence \cite{threegpp2026ts23288}.

\noindent\textbf{Typed action, validation, and coordination.}
Future work should define interfaces for intent representation, semantic state, typed actions, and evidence logs. Table~\ref{tab:semantic-action-grammar} is a starting point, but the action interface must remain compatible with 5GS architecture and procedures rather than inventing an unconstrained agent-only control plane \cite{threegpp2026ts23501,threegpp2026ts23502}. RAN-side systems should provide feasibility, QoE, energy, timing, and post-execution feedback; grounding infrastructure should provide RAG/KG, policy governance, secure tool use, and model lifecycle control.

\noindent\textbf{Lifecycle integration and scalability.}
The interface must be integrated with service inventory, OSS/BSS, SMO/MANO, policy control, analytics, and assurance rather than deployed as a parallel agent-only control plane. Open questions include authority delegation, objective conflicts, state synchronization, signaling overhead, inference placement, cost attribution, SLA/SLO/KPI decomposition, and evidence retention. Scalability should be reported in both network and management terms: affected sessions, NFs, slices, agents, tool calls, coordination messages, model latency/cost, and operator interventions.

\noindent\textbf{Benchmark and deployment path.}
Short-term work should complete typed schemas, policy validators, and a grounded single-loop prototype. Medium-term work should add RAN-Core feasibility exchange, multi-agent authority, rollback, abstention, audit traces, and the reproducible task-card suite in Table~\ref{tab:benchmark-task-cards}. Long-term work should move the same episodes into digital-twin/testbed validation and then bounded pilots with operator approval and explicit rollback. The maturity distribution in Fig.~\ref{fig:evidence-maturity-map} identifies the immediate transfer opportunity: connect existing L4 mechanisms across the fragmented Direct action surface instead of interpreting isolated configuration, slice, UPF, or RAN evidence as end-to-end core readiness.

\section{Conclusion}

The coded evidence supports a narrower conclusion than broad AI-native-network visions. Thirty-three of 148 sources directly inform semantic-core management, including 21 at L4 implementation/testbed maturity and one at L3 simulation maturity. Yet these systems stop at partial surfaces---intent parsing, configuration, deployment, service/slice orchestration, analytics, validation, or UPF steering---rather than a typed mobility/session loop from intent through feasibility, rollback, and outcome. The practical opportunity is to connect these ingredients through $\mathcal{G}_{\mathrm{sem}}=\langle I,S,A,V,O\rangle$, binding intent and state to a typed action, deterministic validation, and an auditable outcome.

\noindent Returning to the opening questions, \emph{RQ1} finds coverage that is broad on semantic inputs but narrow on action surfaces---intent, analytics, and RAN surfaces are well represented, whereas typed core mobility/session actions appear in only a handful of sources (Finding~3, Table~\ref{tab:evidence-pool-reading}). For \emph{RQ2}, direct evidence stops at single-loop orchestration and analytics-to-policy control, with standards, RAN systems, digital twins, and benchmarks constraining or supporting that boundary without crossing it (Findings~1 and~2). \emph{RQ3} points to what is missing: pre-execution validation of typed actions, RAN-Core feasibility negotiation, rollback and abstention as first-class outcomes, operator-accountable evidence traces, and episode-level evaluation that localizes failure across the loop.

\noindent\textbf{Limitations and validity boundaries.}
This survey is a focused systematization, not a PRISMA-style or database-exhaustive systematic review. The frozen 148-source snapshot was coded by technical role, control target, action surface, grounding, deployment layer, maturity, directness, and full-text status; 146 records are full-text-screened and two remain scope-only. A two-pass AI-assisted audit covered 22 sources frozen against the earlier 85-source snapshot and nine application rows. It diagnoses coding-pipeline stability, not human inter-rater reliability or taxonomy validity; the 63 later additions received full-text claim-boundary checks but were not added retrospectively.

Searches were bounded by the August 15, 2026 cutoff. IEEE Xplore Q2/Q3/Q6 exports were completely dispositioned, Scopus supplied query counts but not an export, and Web of Science was unavailable in the frozen institutional audit. Focused saturation exclusions and access limits are released explicitly. The resulting counts support an auditable synthesis of retained evidence, not an exhaustive estimate of all relevant publications.

The proposed semantic action schema, worked instance, and benchmark task cards are research interfaces and evaluation blueprints, not released benchmark suites, standardized procedures, or evidence of autonomous closed-loop core control. Standards, NWDAF, RAN-agent systems, digital twins, and wireless-agent benchmarks are used as constraints, feedback counterparts, safety patterns, and evaluation substrates. The two abstract-screened records support scope positioning only; implementation, validation, performance, and deployment claims are restricted to evidence with recorded full-text locations.

\section*{Acknowledgment}
This work has been supported by the Bundesministerium f\"ur Forschung, Technologie und Raumfahrt (BMFTR), Open6GHub+ project, funding code (FKZ) 16KIS2406, and the X-COM project, FKZ 16KISS007K. In accordance with IEEE policy on the use of artificial intelligence in publications, the authors disclose that Fig.~1 and Fig.~3 were generated using Google Gemini from author-written prompts describing the architecture and $\mathcal{G}_{\mathrm{sem}}$ interface concepts defined in Section VI. The AI system was used only to render these illustrative schematics; it was not used to generate data, findings, analysis, or any text in this article.

\bibliographystyle{IEEEtran}
\bibliography{references}

\end{document}